\documentclass[11pt,a4paper]{article}
\usepackage[T1]{fontenc}
\usepackage{amsmath,amsthm,newtxtext,newtxmath,booktabs}
\usepackage[margin=29mm,top=27mm,bottom=28mm,headheight=15pt,headsep=12pt,footskip=30pt]{geometry}
\usepackage{microtype,fancyhdr,xcolor,enumitem}
\definecolor{ink}{HTML}{163A54}
\usepackage[hypertexnames=false,colorlinks,linkcolor=ink,citecolor=ink,urlcolor=ink,bookmarksnumbered]{hyperref}
\hypersetup{pdfauthor={Marcos Cardozo},
 pdftitle={Uniform equilibrium in absorbing games with finitely many players},
 pdfsubject={Equilibrium payoffs in finite absorbing games},
 pdfkeywords={absorbing games, stochastic games, uniform equilibrium, independent strategies, Brouwer degree}}
\newtheorem{theorem}{Theorem}
\newtheorem{corollary}{Corollary}
\newtheorem{lemma}{Lemma}
\newtheorem{proposition}{Proposition}
\newtheorem*{target}{Safe product proposition}
\newcommand{\eps}{\varepsilon}

\newcommand{\E}{\mathbb E}

\newcommand{\one}{\mathbf 1}
\newcommand{\K}{\mathcal K}
\newcommand{\Ssq}{\mathcal S}

\newcommand{\clip}{\operatorname{clip}}

\newcommand{\many}{\mathcal B}
\begin{document}
\thispagestyle{plain}
\begin{center}
{\fontsize{21}{24}\selectfont\bfseries Uniform equilibrium in absorbing games\\[3pt]with finitely many players\par}
\vspace{6pt}{\large Marcos Cardozo\par}
\vspace{2pt}{\normalsize Universidad Cat\'olica del Uruguay\par}
\vspace{4pt}{\small 16 December 2026\par}
\end{center}

\begin{abstract}
\noindent
We give a direct proof that every absorbing game with finitely many players and actions admits a uniform equilibrium payoff. This resolves the question left open by Solan (1999) for four or more players. Players randomize independently and observe realized actions. For each accuracy, one strategy profile works at every sufficiently long horizon, with a common threshold for all unilateral deviations. The same profile bounds the expected lower limit of realized average payoffs under compliance and the expected upper limit under deviations. The proof gives two alternatives. Either play can be made to absorb with arbitrarily high probability by a finite date, or a single product distribution keeps the game live and can be used at every accuracy until an alarm. The key step treats two players who can each change actions safely but whose joint change can cause absorption and harm a third player.
\end{abstract}

\section{The result and the argument}

There are $n\ge1$ players with finite nonempty action sets $A_i$. At the live state they choose actions simultaneously. The current payoff is $g(a)$, the probability of absorption is $p(a)$, and on absorption the payoff at every subsequent date is $r(a)$. Otherwise play returns to the live state. Each player's behavioral strategy assigns a distribution to every finite public history of realized actions. Only the choices made while the game is live affect payoffs. Draws are independent given the history. All claims concern deviations from the initial history. We use Solan's two long-run comparisons \cite[Definitions 3.1--3.2]{solan}. Write $\bar g_T$ for the realized average of the first $T$ payoffs.

\pdfbookmark[2]{Theorem 1}{theorem-one}

\begin{theorem}\label{th}
There is a vector $w$ such that for every $\eps>0$ there are a profile $\sigma$ and a common $T_0$ with the following properties for every player $i$, every behavioral deviation $\tau_i$ and every $T\ge T_0$.
\begin{align*}
 \E_\sigma \bar g_{T,i}&\ge w_i-\eps,&
 \E_{\tau_i,\sigma_{-i}}\bar g_{T,i}&\le w_i+\eps,\\
 \E_\sigma\liminf_T\bar g_{T,i}&\ge w_i-\eps,&
 \E_{\tau_i,\sigma_{-i}}\limsup_T\bar g_{T,i}&\le w_i+\eps .
\end{align*}
\end{theorem}

Call a product distribution \emph{safe} if it gives zero probability to absorption. Write $\ell_i$ for player $i$'s limiting discounted minmax payoff (Lemma~\ref{floor}). The proof yields the following alternatives.

\pdfbookmark[2]{Corollary 1. Two forms of play}{two-forms}

\begin{corollary}[Two forms of play]\label{cor:alternatives}
One can choose $w$ and the profiles in Theorem~\ref{th} so that at least one of the following holds.
\begin{enumerate}[label=(\roman*),leftmargin=*,itemsep=3pt,topsep=3pt]
\item \textbf{Absorption.} For each $\eps>0$, play under compliance absorbs by a finite date with probability at least $1-\eps$. In the finite trees of Section~\ref{sec:tree}, both the prescribed payoffs and the best unilateral payoffs approach $w$ along a sequence with survival probability tending to zero.
\item \textbf{Safe play.} For every $\eps$ the players use the same safe product $x$ until an alarm, with $w=\E_x g$. Each $w_i$ is at least $\ell_i$. If a unilateral change by $j$ at $x$ can cause absorption, the conditional mean payoff upon absorption is at most $\ell_j$ for $j$ and at least $\ell_i$ for each $i\ne j$.
\end{enumerate}
\end{corollary}

In 1999 Solan \cite[Theorem 3.3 and Section 9]{solan} proved both lines of Theorem~\ref{th} for three players and left open whether they hold for four or more. His four-player example shows why his construction can fail.

\newpage

\pdfbookmark[2]{How the proof of Theorem 1 works}{roadmap}
\subsection*{How the proof of Theorem~\ref{th} works}

\paragraph{Can finite trees induce absorption?}
Pay the permanent reward if play absorbs in a finite tree and the vector $\ell$ if it survives. Can we make both the probability of survival under compliance and the largest gain from a unilateral deviation arbitrarily small? Let $\mu$ be the infimum of the larger of these two errors (Section~\ref{sec:tree}). Even when $\mu=0$, a deviation can make survival likely. We show how to identify whom to punish at the surviving histories with sufficiently small error. This implements alternative~(i).

\paragraph{What must we find if $\mu>0$?}
Write $v_i(x)$ for the best conditional absorbing payoff that $i$ can obtain by changing actions alone against $x_{-i}$. It suffices to find a safe $x$ such that
\[
              v_i(x)\ \le\ \ell_i\ \le\ \E_x g_i\qquad\text{for every }i .
\]
Inducing absorption pays at most $\ell_i$ in conditional mean. Compliance pays at least $\ell_i$. If a player tries to raise the live payoff, the others can monitor realized actions and, after an alarm, hold that player to within any tolerance above $\ell_i$ (Lemma~\ref{play}). Both inequalities follow by taking a limit in the safe product proposition~\eqref{eq:goal} of Section~\ref{sec:live}.

\paragraph{Why look at continuation payoffs?}
The price $L(D)$ measures how closely a finite tree can deliver $D$ while deterring deviations and making absorption likely. When $\mu>0$, a one-stage equilibrium with continuation $D$ and positive probability of absorption yields a cheaper target. Thus at a global minimum of $L$ every one-stage equilibrium is safe. This gives only $v(x)\le D$, and $D$ may be well above $\ell$. We need a product that passes the tests even with all bounds just below $\ell$.

\paragraph{How do we reach the lower corner?}
Take a box $P$ with lower corner $F$, where $F_i=\ell_i-h/2$ for small $h>0$. A safe product $x$ is \emph{strict} at $D$ if $v_i(x)<D_i$ for all $i$. When $v_i(x)<\ell_i-h/4$, \emph{protection} requires that $i$ earn at least $\ell_i-h/4$ in expectation both in live play and conditional on absorption induced by another player acting alone. Suppose no protected safe product is strict at $F$.
\begin{enumerate}[leftmargin=*,itemsep=4pt,topsep=4pt]
\item \textbf{Reduce the candidates.} Wherever continuous local descent fails, including at a price minimum, Proposition~\ref{box} excludes protected $x$ with $v(x)\le D$ if several players can change safely. Section~\ref{sec:labels} selects a finite list of protected products, called labels, from the remaining possibilities.
\item \textbf{Count at a minimum.} We perturb the one-stage game. At a minimum of $L$ in a component of $\{L<a\}$, every cheaper output lies outside that component. Proposition~\ref{count} identifies the safe limits as the labels strict there. Each contributes $+1$ to the Brouwer degree, a signed count of solutions returning to the component.
\item \textbf{From one point to the whole component.} Proposition~\ref{prop:transport} shows that every label counted at the minimum stays strict throughout the component. Take $a$ above every price. The component is then the whole box and the total degree is one. Hence one label is strict everywhere, including at the lower corner, a contradiction.
\end{enumerate}
The contradiction proves \eqref{eq:goal} for each sufficiently small $h$. Letting $h$ tend to zero gives alternative~(ii). Only the argument by contradiction restricts us to the finite list. The product sustaining safe play may itself allow several players to change safely.

\newpage

\paragraph{Two long-run comparisons.}
Halving the tolerance bounds the unilateral gain by $\eps$. The same profiles work for sufficiently patient normalized discounts, with arbitrarily small additional error. Indeed, at discount factor $d$ the normalized payoff is the weighted sum of $\bar g_T$ with weights $(1-d)^2T d^{T-1}$. They sum to one, and their mass before $T_0$ tends to zero uniformly over deviations. The result allows arbitrary payoff signs, ties and zero sets of $p$.

Even with two players, a profile can satisfy the first line with zero error at every horizon and fail the second.

Suppose player~1 has one action and player~2 is indifferent, with payoff zero throughout. Player~2 can keep play live by choosing $+1$ or $-1$, paying that amount to player~1, or absorb at zero for both. Choose the first sign by a fair draw and alternate signs in successive blocks of lengths $k!$, $k=1,2,\ldots$. The expected payoff is zero at every date, and neither player can gain in any finite or discounted game. Since $\sum_{j<k}j!\le 2(k-1)!$ for $k\ge2$, the average at the end of each block approaches that block's sign. Player~1's realized averages therefore have lower and upper limits $-1$ and $1$ on both paths. Immediate absorption supports the same zero payoff under both comparisons.

Neyman \cite[Theorem 3.1 and Section 5.1]{neyman} obtains lim-average equilibria in a model whose finite-game application makes the chosen mixed actions observable. As Remark~4.7 there explains, a horizon for a given gain bound can depend on the deviation. Here only realized actions are public, and $T_0$ is common to all deviations.

\paragraph{Normalization.}
Normalize payoffs to $[-1/2,1/2]$. Inequalities between vectors are componentwise. On products of mixed actions use the sum of the coordinate $\ell^1$ distances. All constants and neighborhoods may depend on the fixed game. If every profile is safe, repeating a Nash equilibrium of the live game gives the result by the bounded martingale difference law. Henceforth suppose some pure profile has positive hazard.

\section{Individual bounds and finite trees}\label{sec:tree}

Use multilinear expectations on the product $X=\prod_i\Delta(A_i)$. Write $q(x)=\E_x p$, $P_{ia}(x)=\E_{a,x_{-i}}p$, and $R(x)=\E_x[pr]/q(x)$ when $q(x)>0$. We write $x^{ia}$ for replacement by a pure action and $R^{ia}(x)=R(x^{ia})$ when defined. Put
\[
 H_i(a,x,z)=\E_{a,x_{-i}}[p(r_i-z)],\qquad
 G_x(D)=D+\E_x[p(r-D)].
\]
In this notation the best solo receipt $v_i(x)$ at a safe $x$ is the largest $R_i^{ia}(x)$ over positive $P_{ia}(x)$, with empty maximum $-\infty$.

\begin{lemma}\label{floor}
There are individual bounds $\ell_i\in[-1/2,1/2]$. For any $\eta>0$ the opponents can hold player $i$ to expected total payoff at most $T(\ell_i+\eta)+C_\eta$ at every horizon, and expected upper average at most $\ell_i+\eta$. They can restart this plan at any live history. Also $\max_a H_i(a,x,\ell_i)\ge0$ for all $x$. For $z<\ell_i$ and all sufficiently small $u\ge0$, uniformly in opponents,
\[
 \max_a \{H_i(a,x,z)+u(\E_{a,x_{-i}}g_i-z)\}\ge0.                 \tag{1}
\]
\end{lemma}
\begin{proof}
Take $\ell_i$ to be the limit as $u\downarrow0$ of
\[
 \min_{x_{-i}}\max_a
 \frac{\E_{a,x_{-i}}[pr_i+u g_i]}{P_{ia}(x)+u}.
\]
The minimized expression is bounded and semialgebraic in $u>0$ by projection, hence has a limit by one-variable monotonicity. This is the discounted minmax expression with $u$ the odds of the current date. For $z<\ell_i$ the minimum exceeds $z$ for every sufficiently small $u>0$. Clearing the denominators gives (1). Let $u\downarrow0$ and then $z\uparrow\ell_i$ for the assertion at zero.

For completeness, fix $z=\ell_i+\eta/2$, with $0<\eta<1/2$. Against the minimizing opponents and every response the conditional expectation of $p(r_i-z)+u(g_i-z)$ is at most $-\eta u/4$ for sufficiently small positive $u$. On live dates use $u(S)=\alpha\min(1,e^{\beta S})$, with $S$ the running sum of live $g_i-z$, initially zero. Include the transition date in that sum and then freeze it. For $V(s)=\int_{-\infty}^s u(t)\,dt$ and $|l|\le2$,
\[
 V(s+l)-V(s)\le u(s)l+2e^2\beta u(s) \qquad(0<\beta\le1).
\]
Choose $\beta$ so the last coefficient is below $\eta/8$, then $\alpha$ so the conditional inequality applies and $V(0)=\alpha/\beta<\eta/2$. Summation up to $T$ gives, with $\tau$ the absorption date,
\[
 \E[\one_{\tau\le T}(r_i-z)]+\E V(S_T)
       +(\eta/8)\E\sum_{t\le T,\ t\le\tau}u(S_{t-1})\le V(0).
\]
The first term is bounded below by $-2$. Hence the expected number of live dates starting with $S\ge0$ is bounded, since each adds $\alpha$ to the sum. The positive part of $S_T$ is at most two plus twice this count. The total payoff through $T$, less $Tz$, is
\[
 S_T+\sum_{t=1}^T\one_{\tau<t}(r_i-z).
\]
Each summand in the second term has mean at most $V(0)$ by the prefix bound. This gives the cumulative assertion. On infinite survival $\limsup S_T/T\le0$ almost surely. On absorption the average converges to $r_i$. Bounded convergence in the first term of the preceding expectation bound gives $\E[\one_{\tau<\infty}(r_i-z)]\le V(0)$, proving the other assertion.
\end{proof}

\paragraph{A distribution with two guarantees.}
Suppose $x$ is safe and $v_i(x)<\ell_i$. There is a distribution $t_i$ on the safe replies to $x_{-i}$ with live mean $\E_{t_i,x_{-i}}g_i\ge\ell_i$ against the original opponents. The same $t_i$ satisfies the absorption bound
\[
 \E_{t_i,a_j,x_{-\{i,j\}}}[p(r_i-\ell_i)]\ge0
             \qquad(j\ne i,\ a_j\in A_j).
\]
If these affine inequalities had no common solution, strict separation would give a nonnegative weighted sum of their slacks that is strictly negative on every safe reply. Let each opponent independently replace its draw by the listed actions with probabilities $\gamma$ times their weights, and take $u$ equal to $\gamma$ times the live weight. At $z=\ell_i$ the first-order coefficient of the expression inside the maximum in (1) is precisely this weighted sum on each safe reply. It remains strictly negative at a fixed slightly smaller $z$. Unsafe replies lose strictly already at order zero. This contradicts (1). In particular, when there is just one safe reply, that reply itself gives both guarantees.

\subsection*{The finite-tree test}
Take all finite public trees with independent draws. Each nonterminal node specifies a successor after every surviving action profile, including those of zero prescribed probability. The trees pay only $r$ at absorption and an artificial vector $\ell$ at any live leaf. Include the immediate leaf. Let $\K$ be the compact closure of the triples $(U,Z,b)$ of prescribed expected reward, vector of best unilateral rewards and prescribed live-leaf probability. A different response is optimized in each coordinate. Backward induction and Lemma~\ref{floor} give $Z\ge\ell$. Put
\[
 \mu=\min_{\K}\max\{b,\max_i(Z_i-U_i)\}.
\]
If $\mu=0$, compactness and $Z\ge U$ yield $(w,w,0)\in\K$ for some $w$. We explain why this $w$ works in Theorem~\ref{th}. The artificial leaf must be replaced by play in the actual game. The difficulty is that under a deviation the probability of reaching such a leaf can be large.

\paragraph{Identifying a deviator.}
We adapt the argument of \cite[Theorem~2.6]{blame}. Let $\nu$ be the prescribed subprobability law on live leaves. Fix any prior on deviator identities and pure contingent deviations. Write $\lambda_i$ for the probability of identity $i$ and $\nu_i$ for the live-leaf law conditional on $i$. Conditioning on past play gives a behavioral response for each $i$, with arbitrary choices on null events. Let $\nu_{ij}$ use both response kernels. Multiplication along the full history of a leaf $s$ gives
$\nu_i(s)\nu_j(s)=\nu(s)\nu_{ij}(s)$ for $i\ne j$, even at null histories.

At $s$ write $a_i=\lambda_i\nu_i(s)$, $A=\sum_i a_i$ and $M=\max_i a_i$. Assigning a maximizing identity misses mass $A-M$. Since $\sum_i a_i^2\le AM$,
\[
 (A-M)^2\le A(A-M)\le\sum_{i\ne j}a_i a_j
       =\nu(s)\sum_{i\ne j}\lambda_i\lambda_j\nu_{ij}(s).
\]
Sum the square roots over $s$ and apply Cauchy--Schwarz. Since $\sum_s\nu(s)=b$ and $\sum_s\nu_{ij}(s)\le1$, the total missed mass is at most $\sqrt{b(1-\sum_i\lambda_i^2)}\le\sqrt{(1-1/n)b}$.
Finite minimax gives one randomized assignment with this last bound against every deviation, since a behavioral strategy in a finite tree can be presampled as a pure contingent plan. Choosing the most probable assignee at each leaf at most doubles the error, since any missed player had assignment probability at most $1/2$.

At each live leaf use Lemma~\ref{floor} for that assignee. Take $C_\eta$ common to all players by taking the maximum. For a tree of depth $N$, the upper bound against a deviation is $Z_i+\eta+4\sqrt{(1-1/n)b}$, with additional error $(2N+C_\eta)/T$ for $T\ge N$. Under compliance the lower bound is $U_i-2b$, with additional loss $2N/T$ for finite averages. Indeed the initial stretch costs at most $2N/T$ and disappears in both realized limits. At live leaves a mistaken assignment costs at most two, and the total expected loss under compliance is at most $2b$. When $\mu=0$ fix $(w,w,0)\in\K$. Choose an approximating tree and a small $\eta$ to control the limiting errors, then a common $T_0\ge N$ large enough for the finite averages.

\subsection*{When the finite-tree test fails}

This completes the proof when $\mu=0$. Suppose $\mu>0$. No finite tree can then make both errors arbitrarily small. We use this positive lower bound to obtain a strict price decrease whenever we can prepend an equilibrium with positive probability of absorption.

\paragraph{The price of a target.}
Fix $0<h<\min(\mu/4,1/8)$. Write $F_i=\ell_i-h/2$, $z_i^*=\ell_i-h/4$ and $P=\prod_i[F_i,1]$. Put
\[
 L(D)=\min_{\K}\left\{\|U-D\|_1+b+W\sum_i(Z_i-D_i-h)_+\right\},
 \qquad W=\frac{4(n+1)}h .
\]
The first term measures payoff mismatch, the second is the probability of survival, and the last penalizes profitable responses above the allowance $D_i+h$. The price $L$ is continuous by compactness. The immediate leaf gives $L\le 2n+1$, so at a minimizer every excess $(Z_i-D_i-h)_+$ is at most $(2n+1)/W<h/2$. Since $Z_i-U_i\le (Z_i-D_i-h)_++h+|D_i-U_i|$, the definition of $\mu$ gives
\[
                    \|U-D\|_1+b\ge\mu-h-(2n+1)/W>2h .
\]
We may attach finite prefixes to elements of $\K$, with different suffixes at different histories, by finite approximation and continuity of backward induction.

\paragraph{An ordinary one-stage equilibrium.}
At input $D$ take a Nash equilibrium $x$ with payoffs $pr+(1-p)D$. For each player the response operator $s\mapsto\max_a\{s+H_i(a,x,s)\}$ is monotone and nonexpansive, and its value at $D_i$ is $G_x(D)_i$. Its value at $\ell_i$ is at least $\ell_i$ by Lemma~\ref{floor}. Hence $G_x(D)_i\ge\min(D_i,\ell_i)$ and $G_x(D)\in P$. Prepending this row with the same fresh minimizing suffix after every survival gives
\[
 L(G_x(D))\le L(D)-2h q(x) .                                    \tag{2}
\]
Indeed the first two costs contract by $1-q(x)$ and the response operator increases its value above $G_x(D)_i$ by at most $(Z_i-D_i)_+$, so no penalty increases.

\paragraph{Why minimizing the price is insufficient.}
Let $D^*$ minimize $L$ on $P$. By (2) every Nash equilibrium $x$ of the auxiliary game at $D^*$ is safe. Following $x$ therefore pays $D_i^*$ in that game. A pure deviation $a$ changes this payoff by $P_{ia}(x)(R_i^{ia}(x)-D_i^*)$ whenever $P_{ia}(x)>0$. Thus $v_i(x)\le D_i^*$. Two difficulties remain. The minimizer need not lie near $F$, and the auxiliary game ignores live payoffs altogether. We must control the solo receipts at the lower corner and ensure that live play pays enough to deter deviations.

\section{Local descent from safe products}\label{sec:motions}

At a safe equilibrium (2) gives no decrease. Lemmas~\ref{motion} and~\ref{limit} show how rare attempts to absorb can still lower the price. We then give the test for sustaining safe play (Lemma~\ref{play}). The link is a tie. When a solo attempt pays exactly the continuation value, it can lower the price while keeping its owner's coordinate fixed, provided the other players at their floors are protected.

Call $D\in P$ \emph{regular} if on some relative neighborhood there are $t_0>0$ and a continuous map $(D',t)\mapsto Y_t(D')\in P$, $0\le t\le t_0$, starting at $D'$ and strictly reducing $L(D')$ for every $t>0$. Regularity is open. Every local minimum is nonregular. We need the wider class of nonregular points because two components of $\{L<a\}$ may meet as $a$ rises. Section~\ref{sec:eliminate} shows why a regular point cannot be such a meeting point. Write
\[
 E_i(x)=\max_a\{\ell_i+H_i(a,x,\ell_i)\}.
\]
At a safe $x$ with $v(x)\le D$ we have $E_i(x)\le\max(\ell_i,D_i)\le D_i+h/2$.

\subsection{Short blocks}

A neighbor at a safe product $x$ replaces a nonempty set $J$ of players by pure actions outside their supports. It has positive hazard $p_J$ and every proper subreplacement has zero hazard. Write $R^J$ for its conditional receipt. In sums over neighbors the index $J$ includes the specified actions, so different choices by the same set of players count separately. Call $j$ the owner when $J=\{j\}$. This is Solan's minimality condition \cite[Definition 4.4]{solan}.

\begin{lemma}\label{motion}
Let $x$ be safe and $v(x)\le D$. Take a finite probability mixture $(\pi_J)_J$ of neighbors with receipt $R=\sum_J\pi_J R^J$. Assume each singleton used pays its owner $D_j$. For each $i$ let $\mathcal J_i$ denote the singleton terms owned by $i$. Define
\begin{equation}
 Y_t(z)_i=z_i+t\sum_{J\notin\mathcal J_i}\pi_J(R_i^J-z_i).
                                                        \tag{3}\label{eq:motion}
\end{equation}
For $z\in P$ sufficiently near $D$, $0<t\le h/32$ and $Y_t(z)\in P$,
\[
                   L(Y_t(z))\le L(z)-ht.
\]
If $R_i\ge F_i$ whenever $D_i=F_i$, then $D$ is regular. A sole singleton gives a motion that preserves its owner's coordinate. A sole neighbor with at least two participants gives the exact segment $(1-t)z+tR$ whenever the endpoint lies in $P$.
\end{lemma}
\begin{proof}
In the last assertion the bounds on $z,t$ still apply. For the regularity assertion, on each binding floor the omitted singleton terms pay exactly $F_i$. Hence $\sum_{J\notin\mathcal J_i}\pi_J(R_i^J-F_i)\ge0$ there, and other floors have slack. The upper faces are respected since receipts are at most $1/2$. Thus \eqref{eq:motion} maps a neighborhood into the box for all sufficiently small $t$.

Fix $z\in P$ with $\|z-D\|_\infty<h/16$ and take a minimizing suffix $(U,Z,b)$ at $z$. Order the positive weights arbitrarily. Use a separate block of $m$ dates for each neighbor, with conditional block hazard $u_J$, date hazard $q_{Jm}$, and individual substitution probability $s_{Jm}$ given by
\[
 u_J=\frac{t\pi_J}{1-t\sum_{I<J}\pi_I},\qquad
 q_{Jm}=1-(1-u_J)^{1/m},\qquad
 s_{Jm}=(q_{Jm}/p_J)^{1/|J|}.
\]
On each date the participants independently substitute their indicated actions with this probability, otherwise drawing from $x$. All others draw from $x$. For large $m$ this is feasible. By minimality only the full substitution can absorb, giving exactly the date hazard shown and conditional receipt $R^J$. The survival products telescope. The total mass absorbed in block $J$ is $t\pi_J$ before tests, so on attaching the suffix we obtain
\[
                 U'=(1-t)U+tR,\qquad b'=(1-t)b.
\]
Also $\sum_J m q_{Jm}\le-\sum_J\log(1-u_J)=-\log(1-t)$.

\paragraph{The test.}
Fix $t>0$ for the moment. We first let $m\to\infty$ at a fixed test threshold $\gamma>0$, and only then let $\gamma\downarrow0$. Start at the end of the list with benchmarks $B_i=z_i+h$. Recurse backwards using $G$ at each date, except that a solo owner's benchmark stays constant on that owner's dates. Ignoring some dates can only reduce the cumulative hazard, so $|B_i-z_i-h|\le2t$ throughout. At a date with prescribed product $y$ write $B^-,B^+$ for the before and after benchmarks. For each observed own draw $a$ record
\[
 d_i(a)=B_i^++H_i(a,y,B_i^+)-B_i^-.
\]
On survival, stop at the artificial leaf if an action outside the prescribed support is observed or any player's cumulative sum since the start exceeds $\gamma$. Otherwise continue. For the stated $t,z$ and all large $m$, uniformly over dates and actions,
\[
 \ell_i+H_i(a,y,\ell_i)\le B_i^-,\qquad \ell_i\le B_i^+ .
\]
Indeed, $B_i^\pm-E_i(x)\ge h/2-\|z-D\|_\infty-2t>3h/8$ and $B_i^\pm-\ell_i\ge h/2-2t$. The prescribed date products converge uniformly to $x$.

\paragraph{Responses, including a refusal to substitute.}
Put $\Delta_i=(Z_i-z_i-h)_+$. At any reached history before a test has failed, let $c\le\gamma$ be player $i$'s cumulative sum. We claim that the best response from this date on has value at most
\[
                  B_i^-+\gamma-c+\Delta_i .
\]
At the suffix the bound follows from $Z_i\le z_i+h+\Delta_i$. For the induction step fix the current own draw $a$ and put $d=d_i(a)$, $P_a=P_{ia}(y)$. If $a$ is outside the prescribed support or $c+d>\gamma$, the stopping condition is known given $a$, before observing the other draws. On survival the leaf is certain. Including absorption, the score is at most $\ell_i+H_i(a,y,\ell_i)\le B_i^-$. For a supported $a$ with $c+d\le\gamma$, a crossing by another player can only lower the continuation bound since $\ell_i\le B_i^+$. The induction hypothesis gives
\[
 B_i^-+d+(1-P_a)(\gamma-c-d+\Delta_i)
       \le B_i^-+\gamma-c+\Delta_i .
\]
This proves the claim for every action and hence every behavioral response. At the start the bound is $B_i^{\rm start}+\gamma+\Delta_i$.

For example, a member of a nonsingleton neighbor who refuses to substitute faces zero hazard on a baseline draw by minimality. Its recorded increment is then $B_i^+-B_i^-=q(y)(B_i^+-R_i^J)$. Even when this is positive throughout a block, the induction covers both crossing and never crossing. It also allows a player to use a negative balance accumulated on earlier dates.

\paragraph{Compliance.}
On a solo owner's own dates its increments are zero on baseline draws and nonpositive on substitution, by $R_j^J=D_j$ and the $h$ slack. Omit these dates from that player's sum when bounding upward crossings. On all remaining player-dates the increments are centered. If a neighbor has $r$ participants and each substitutes with probability $s$, the conditional hazard on an outsider's supported draw is at most $s^r$. For a participant with $r\ge2$ it is at most $s^{r-1}$. Indeed every proper subreplacement is safe on every combination of the remaining support actions, by nonnegativity of $p$. Thus the largest supported conditional hazard $\beta_m$ on the remaining player-dates tends to zero. Take $\beta_m=0$ if there are none.

The variance on each of these dates is at most $4q(y)\beta_m$, since $|H_i(a,y,B_i^+)|\le2P_{ia}(y)$. Presample the independent draws for the whole schedule. The maximal inequality for centered independent sums and a union bound give a crossing probability at most $4n[-\log(1-t)]\beta_m/\gamma^2$. This tends to zero at fixed $t,\gamma$. The estimates for prescribed $U',b'$ therefore pass to the limit as $m\to\infty$. Now let $\gamma\downarrow0$ in the compact closure, using finite approximations to the suffix. The response bound holds throughout these limits.

\paragraph{Comparison of the two costs.}
Fix $i$ and write $B^-,B^+$ now for its benchmarks before and after a whole block $J$. On a retained block $J\notin\mathcal J_i$, the recursion gives $B^--B^+=u_J(R_i^J-B^+)$. Since $0\le u_J-t\pi_J\le t u_J$, $R_i^J-z_i\le2$ and $B^+\ge z_i+h-2t$,
\[
 B^--B^+\le t\pi_J(R_i^J-z_i)+(4t-h)u_J\le t\pi_J(R_i^J-z_i).
\]
Omitted blocks contribute zero. Summing gives $B_i^{\rm start}\le Y_t(z)_i+h$, even if all blocks are omitted. Thus the limiting response penalty at $Y_t(z)$ is at most the original penalty at $z$. Each omitted singleton pays its owner $D_i$ and is omitted only for that owner. Hence
\[
 \|U'-Y_t(z)\|_1+b'
 \le (1-t)(\|U-z\|_1+b)+t\|z-D\|_\infty .
\]
Since $\|U-z\|_1+b>2h$ and $\|z-D\|_\infty<h/16$, the decrease exceeds $ht$.
\end{proof}

\begin{lemma}\label{limit}
Suppose $x_k\to x$ safe, $q(x_k)>0$, $v(x)\le D$, and
$\liminf R_i(x_k)\ge F_i$ for $D_i=F_i$. Assume each action $a$ with $P_{ia}(x)>0$ and $\limsup x_{k,i}(a)/q(x_k)>0$ pays $R_i^{ia}(x)=D_i$. Then $D$ is regular.
\end{lemma}
\begin{proof}
Condition on the exact list of actions drawn outside the limiting supports. Given this list, the remaining draws converge to their product at $x$. A list with zero limiting hazard has identically zero hazard whenever present, since each combination of the remaining support actions is safe. If a proper sublist has positive limiting hazard, the ratio of the longer list's probability to the shorter one's tends to zero whenever the longer list occurs. Each extra action contributes its probability divided by that player's probability of staying in the limiting support. Hence the longer list's share of absorption vanishes.

Pass to a subsequence on which all the finitely many shares converge. Their positive limits give a mixture of neighbors with the required floor bounds. A singleton of positive limiting share has $\limsup_k x_{k,i}(a)/q(x_k)>0$, so its owner receives $D_i$. Apply Lemma~\ref{motion}.
\end{proof}

\subsection{Protection, live play and ties}\label{sec:live}

Say that $x$ protects $i$ if its live mean is at least $z_i^*$ and every positive-hazard single replacement by another player pays $i$ at least $z_i^*$ in conditional mean.
Call $x$ \emph{protected} if it protects every $i$ with $v_i(x)<z_i^*$. In particular a player whose best solo receipt is higher need not pass any test for this definition.

\begin{lemma}\label{play}
If $x$ is safe and $v_i(x)\le\ell_i\le\E_x g_i$ for every player, then $w=\E_x g$ satisfies Theorem~\ref{th}.
\end{lemma}
\begin{proof}
Write $\bar g=\E_x g$ and $f_i(a)=\E_{a,x_{-i}}g_i$. Repeat $x$ and flag any action outside its prescribed support immediately. Also flag player $i$ at any date $m\ge N$ when
\[
               m^{-1}\sum_{t=1}^m f_i(a_{i,t})>\bar g_i+\alpha ,
\]
where $a_{i,t}$ is its public action at date $t$. On survival after an alarm use the punishment of Lemma~\ref{floor} with tolerance $\eta$ for the first flagged player, breaking ties in a fixed order.

Presample independent draws from $x$ forever. At fixed $\alpha>0$ the probability $\rho_N$ of any alarm in these samples tends to zero by the strong law, since $\E_{x_i}f_i=\bar g_i$. Under compliance, suppressing all alarms gives the live mean at every horizon and almost surely in the limit. Against any deviation by $i$, suppress only the opponents' alarms. Coupling until the first suppressed alarm costs at most $\rho_N$ in either comparison, uniformly over deviations, since the payoff range has length one.

Write $a_t=a_{i,t}$ and let $M$ be the first alarm date of $i$, possibly infinite. Absorption before $M$ is impossible. By the last passing prefix and at most one further draw,
\[
 \sum_{t=1}^{M\wedge T}(f_i(a_t)-\bar g_i)\le N+\alpha T .
\]
For prefixes of length at most $N$ this follows from the payoff range. Actual live payoffs minus these conditional means have a stopped sum of expectation zero, since participation at each date is determined before that date's draws. On perpetual unflagged play their averages vanish almost surely by the bounded martingale difference law.

The past and player $i$'s current action $a_t$ determine whether $M=t$. On that event the opponents still draw from $x_{-i}$. If $P_{i a_t}(x)>0$, conditioning further on absorption gives the mean receipt $R_i^{i a_t}(x)\le v_i(x)\le\ell_i$. On survival we may condition on the full history through $t$ and apply Lemma~\ref{floor}. The punishment bounds the expected payoff over the remaining $T-t$ dates by $(T-t)(\ell_i+\eta)+C_\eta$ for $t\le T$. Since $\ell_i\le\bar g_i$, the expected finite average under a deviation with opponents' alarms suppressed is bounded by
\[
       \bar g_i+\eta+\alpha+(N+C_\eta)/T .
\]
For the expected upper average, sum the corresponding conditional bounds over finite alarm dates and use the almost sure bound on infinite unflagged paths. This gives the same upper bound without the last fraction. Take $\eta,\alpha$ small, then $N$ and finally the horizon threshold large. Reinstating the suppressed alarms proves the result.
\end{proof}

\paragraph{Walls.}
For a fixed safe $x$ put
\[
 O_x=\{D\in P:D_i>v_i(x)\text{ for every }i\}.
\]
Say $x$ is \emph{strict} at these inputs. Its \emph{wall} consists of $D\in P$ with $D\ge v(x)$ and equality somewhere. At a wall of a protected $x$, a tied player $j$ has a maximizing singleton. It pays its owner $D_j$ and every other player $i$ with $D_i=F_i$ at least $z_i^*$, since $v_i(x)\le F_i<z_i^*$. Lemma~\ref{motion} gives regularity with a motion preserving coordinate $j$. From the tied input this path stays outside $O_x$, even if other inequalities cease to hold.

\pdfbookmark[2]{The safe product proposition (S)}{safe-proposition}
\subsection*{The remaining existence problem}

\begin{target}
Suppose $\mu>0$ and some pure profile has positive hazard. For every $0<h<\min(\mu/4,1/8)$, with $F_i=\ell_i-h/2$ and protection measured at $z_i^*=\ell_i-h/4$,
\begin{equation}
 \text{there is a protected safe product }x_h\text{ with }v_i(x_h)<F_i\text{ for every }i.
 \tag{S}\label{eq:goal}
\end{equation}
\end{target}

\paragraph{Why \eqref{eq:goal} suffices.}
Since $F$ is the lower corner of $P$, strictness at $F$ is equivalent to strictness throughout $P$. The product $x_h$ may depend on $h$, but a single limiting product will give Corollary~\ref{cor:alternatives}(ii).
Indeed, take such products along $h\downarrow0$ and extract a limit $x$. It is safe. Each product protects every player, since $v_i<F_i<z_i^*$. Thus $\E_x g_i\ge\ell_i$. For each action with $P_{ia}(x)>0$, the corresponding hazards are eventually positive and the conditional receipts converge. This gives $v_i(x)\le\ell_i$ for every $i$. Hence Lemma~\ref{play} applies to this \emph{one} $x$. In addition, by continuity of the unnormalized scores, $\E_{a,x_{-j}}[p(r_i-\ell_i)]\ge0$ for every $i\ne j$ and $a\in A_j$.

\medskip
\noindent\textbf{Standing supposition for Sections~\ref{sec:many}--\ref{sec:transport}.}
Fix $h$ and suppose \eqref{eq:goal} fails. In particular $P\setminus O_x$ contains $F$ for every protected safe product $x$. We will contradict this supposition at the end of Section~\ref{sec:transport}.

\section{Several players with safe choices}\label{sec:many}

Call a player with two or more pure safe replies a \emph{controller}. Two controllers may each change safely on their own and yet cause absorption together at a loss to a third player. With three controllers, each can be the one harmed by the other two. The purpose of this section is to exclude such profiles wherever we will need to count safe equilibria.

For a safe product $x$, let $B_i(x)=\{a\in A_i:P_{ia}(x)=0\}$. It contains the support of $x_i$. Thus $i$ is a controller if $|B_i(x)|\ge2$. Put
\[
             \many=\{x\in X:q(x)=0,\ \text{at least two players are controllers}\}.
\]
This set is closed by finiteness and continuity. Our aim is the following exclusion.

\begin{proposition}\label{box}
Under the standing supposition, if $x\in\many$ is protected, then every $D\in P$ with $D\ge v(x)$ is regular.
\end{proposition}

Let $\Ssq$ be the closure of safe products in which at least two players mix nontrivially. Equivalently take the finite union of all closed products of faces with at least two nonsingleton menus whose pure combinations are safe.
We have $\Ssq\subseteq\many$. Every point of $\many\setminus\Ssq$ is pure. Indeed, if one player mixed, another controller's two safe replies together with the mixing player's support would give a safe rectangle, since all relevant pure hazards are nonnegative. At a pure $V\in\many\setminus\Ssq$, take any two distinct controllers and one alternative safe action for each. Used together they have positive hazard, since otherwise the four combinations would be safe. In the first case the players can run a lottery to mix continuations. In the second, one controller can choose between continuations that agree in that player's coordinate. A rare joint change takes us to such a pair when the first floor binds. In either case, a nonregular $D\ge v(x)$ must be a local minimum. Section~\ref{sec:eliminate} rules out that minimum by following paths towards the wall.

\subsection{Two players can mix safely}

\begin{lemma}\label{lottery}
For $x\in\Ssq$, $L$ is convex on $\{D\in P:E_i(x)<D_i+h\ \forall i\}$.
\end{lemma}
\begin{proof}
For inputs $D^0,D^1$ in the stated set take minimizing suffixes with bounds $c_i^k=\max(Z_i^k,D_i^k+h)$, $k=0,1$. By continuity, fix a safe product $y$ near $x$ with at least two mixers and $E_i(y)<\min_k c_i^k$ for every $i$. We implement a mixture of the suffixes in $\K$ using a jointly controlled lottery \cite{coins}.

Select two mixers. For each, choose an action with probability $0<\rho\le1/2$ and give the draw value $1$ on that action and $-\rho/(1-\rho)$ otherwise. Write $u,w$ for the resulting random variables and $\rho_1,\rho_2$ for the chosen probabilities. Both variables are centered and bounded in absolute value by one. Start the state $s$ at the desired weight $s_0$ of suffix 1. At an interior state play $y$ and, on supported draws, set
\[
 s'=\begin{cases}
 s-suw,&s\le1/2,\\
 s+(1-s)uw,&s>1/2 .
 \end{cases}
\]
This keeps $s'$ in $[0,1]$. Even conditional on one player's supported action, the mean of $s'$ is $s$, since at least one independent centered factor remains. At an endpoint take the corresponding suffix immediately, including on the last date. If still interior after $N$ dates take the leaf $\ell$. An off-support action always gives $\ell$ on survival.

Under compliance $u=w=1$ hits an endpoint, so timeout has probability at most $(1-\rho_1\rho_2)^N$. The stopped state has mean $s_0$. It equals the indicator of selecting suffix 1 except at timeout, so the probability of selecting that suffix differs from $s_0$ by at most $(1-\rho_1\rho_2)^N$.

For responses put $C_i(s)=(1-s)c_i^0+s c_i^1$. At an endpoint this bounds the suffix response and at timeout it bounds $\ell_i$. An off-support action scores at most $E_i(y)<C_i(s)$. A supported action is safe and preserves $C_i(s)$ in conditional expectation. Backward induction therefore bounds every response by $C_i(s_0)$, even if it forces timeout. Letting $N\to\infty$ and using compactness gives the desired mixture of prescribed payoffs and leaf probabilities with these response bounds. The first two costs are convex. Since $c_i^k-D_i^k-h=(Z_i^k-D_i^k-h)_+$, the new penalty is at most the same mixture of the two penalties. This proves the lemma.
\end{proof}

If $x\in\Ssq$ and $D\ge v(x)$, the convexity domain in Lemma~\ref{lottery} contains a relative neighborhood of $D$ by the bound on $E_i(x)$. Thus if $D$ is nonregular it is a relative local minimum of $L$. Indeed a strictly cheaper point in the domain gives a strict descent by straight segments from every input sufficiently close to $D$.

\subsection{Two individually safe changes can absorb together}\label{sec:pair}

\begin{lemma}\label{pair}
If $V\in\many\setminus\Ssq$, $D\ge v(V)$ and $D$ is nonregular, then $D$ is a relative local minimum of $L$ on $P$.
\end{lemma}
\begin{proof}
Fix such a $V,D$. Write $C_i(z)=z_i+h$ and $N=\{z\in P:\|z-D\|_\infty<h/16\}$. We first use a single date on which one controller plays an alternative safe action with probability at most $h/32$, all other play being as at $V$. An observed action outside the prescribed support ends the tree at $\ell$ on survival. For each player $i$ the score of any such action is at most
\[
                 E_i(V)+h/32\le D_i+h/2+h/32<C_i(z)
                 \qquad(z\in N).
\]
Indeed, if $i$ is the signaling controller, its opponents play $V_{-i}$. Otherwise $i$ acts simultaneously with the controller, so for any own action the opponents differ from $V_{-i}$ with probability at most $h/32$. The payoff with this terminal rule lies in $[-1/2,1/2]$.

\paragraph{Eliminating excess responses.}
For every $z\in N$ and every minimizing triple at $z$ we claim $Z_i\le C_i(z)$ for all $i$. Suppose $e=Z_i-C_i(z)>0$. Choose a controller $j\ne i$ and let it play its alternative with probability $\lambda=\min\{h/32,2e/h\}$. The alternative leads to the leaf $\ell$ and the baseline to the minimizing suffix.

Player $i$ has just one supported action. It gives $(1-\lambda)Z_i+\lambda\ell_i\le Z_i-\lambda h/2$ since $C_i(z)\ge\ell_i+h/2$. Every other action gives at most $C_i(z)\le Z_i-\lambda h/2$. Every other player $k$ obtains at most $\max(C_k(z),Z_k)$, including $j$, who can force or suppress the signal. Thus no other penalty increases, and player $i$'s penalty falls by at least
\[
                     W\lambda h/2=2(n+1)\lambda .
\]
Under compliance the safe prefix discards the suffix with probability $\lambda$, so the first two costs rise by at most $(n+1)\lambda$. This contradicts optimality.

\paragraph{A single draw on a coordinate slice.}
For any controller $k$, $z^0,z^1\in N$ with $z^0_k=z^1_k$, and $0\le t\le h/32$, we claim
\begin{equation}
 L((1-t)z^0+t z^1)\le(1-t)L(z^0)+tL(z^1).             \tag{4}\label{eq:slice}
\end{equation}
For $t>0$ use the same one-date signal, now drawn by $k$ with probability $t$, to select between minimizing suffixes at the two endpoints. The baseline selects suffix 0, the alternative selects suffix 1. A respondent other than $k$ playing the baseline faces the weighted mean of the two continuation bounds. The controller can choose its preferred suffix, but its two upper bounds coincide. Off-support actions are covered by the preceding estimate. Hence the mixture satisfies the bounds $C((1-t)z^0+t z^1)$ at zero penalty. The prescribed payoff and leaf probability are the corresponding mixtures, proving \eqref{eq:slice} by convexity of the norm.

Consequently $L(z^1)\ge L(D)$ whenever $z^1\in N$ shares a controller coordinate $z^1_k=D_k$. Otherwise fix such a cheaper $z^1$ and form $u(z^0)$ by replacing its $k$-th coordinate by $z^0_k$. This endpoint varies continuously with $z^0$, stays in $N$ and satisfies $L(u(z^0))<L(z^0)$ throughout a neighborhood of $D$. By \eqref{eq:slice}, the segments $(1-t)z^0+t u(z^0)$ give a continuous descent there for $0<t\le h/32$, contradicting nonregularity.

\paragraph{The first floor.}
Choose two distinct controllers and one alternative safe action for each. Their joint change is a neighbor with hazard $p_0>0$ and receipt $R$. Consider a player $i$ with $D_i=F_i$ who is not a controller. Its only safe action is $V_i$. Every other action has strictly negative $H_i(a,V,\ell_i)$ since $v_i(V)\le F_i<\ell_i$. Give the two controllers their alternatives independently with a common small probability $s>0$. The other actions of $i$ still have strictly negative scores by continuity. The baseline action has score $s^2p_0(R_i-\ell_i)$. Lemma~\ref{floor} forces $R_i\ge\ell_i$.

Thus every member of
\[
                        T=\{i:D_i=F_i,\ R_i<F_i\}
\]
is a controller. The set is nonempty, since otherwise Lemma~\ref{motion} would give regularity. For $z\in P$ near $D$ put
\[
 \tau(z)=\min_{i\in T}\frac{z_i-F_i}{z_i-R_i},
 \qquad Y=(1-\tau(z))z+\tau(z)R.
\]
The denominators are positive, and $\tau(z)\to0$ as $z\to D$. The coordinates in $T$ respect their floors, with equality for at least one $k\in T$. All other binding floors are respected by $R$, the remaining ones have slack at $D$, and upper faces cannot be crossed. For $z$ sufficiently close to $D$ we have $Y\in N$ and $\tau(z)\le h/32$. If $\tau(z)>0$, Lemma~\ref{motion} for this pair lowers the price by at least $h\tau(z)$. If $\tau(z)=0$, then $Y=z$. In either case $Y_k=F_k=D_k$ for a controller, so the slice comparison gives
\[
 L(z)\ge L(Y)+h\tau(z)\ge L(D)+h\tau(z).
\]
This proves the local minimum assertion.
\end{proof}

The controller $k$ can be a third player. If several floors are reached together, the slice comparison already holds for each of them. We may therefore choose $k$ separately at each $z$. The continuous motion used to test regularity above kept $k$ fixed.

\subsection{The first loss of strictness}\label{sec:eliminate}

\paragraph{Incidence at a regular point.}
All topology is relative to the box $P$. Components of open subsets are open and path connected. If $L(y)=b$ and $y$ is regular, there is exactly one component $C$ of $\{L<b\}$ whose closure contains $y$. Indeed, the local motion from $y$ enters a component $C$ immediately. Fix a small positive time $t_0$. Since the motion is continuous in its starting point and $C$ is open, all sufficiently nearby starts have their time-$t_0$ endpoints in $C$. For each such start of price at most $b$, the path over $(0,t_0]$ is connected and lies strictly below $b$, so it lies in $C$. Thus every nearby point of $\{L\le b\}$ lies in $\overline C$, and every nearby point of $\{L<b\}$ lies in $C$. In particular every path from $y$ strictly below $b$ at all positive times enters this same component.

\begin{proof}[Proof of Proposition~\ref{box}]
Fix the protected product $x\in\many$ and write $O=O_x$, $E=P\setminus O$. Section~\ref{sec:live} shows that $E$ is nonempty and every point of $\partial O$ is regular with a descent staying in $E$. The two preceding subsections show that every nonregular point of $O$ is a relative local minimum of $L$.

Suppose there is such a point $y\in O$. Set
\[
 b=\inf_{\gamma}\max_{0\le t\le1}L(\gamma(t)),\qquad K=\{L\le b\},
\]
where the infimum runs over continuous paths in $P$ from $y$ to $E$. Such paths exist by convexity. We construct a subset $S$ of $K$ that is both relatively open and relatively closed, contains $y$ and misses $E$.

If $b=L(y)$, take all nonregular points in $O$ at level $b$. This set is relatively closed in $K$, since regularity is open and no point of $\partial O$ is nonregular. Around each point of the set there is an open neighborhood in $O$ where $L\ge b$. Every point of $K$ in this neighborhood has price $b$ and is itself a relative local minimum, hence is nonregular. This proves relative openness even along a flat set of minima.

If $b>L(y)$, let $H$ be the component of $\{L<b\}$ containing $y$. It misses $E$, since any path in $H$ to $E$ would have a compact image of maximum price strictly below $b$. Take $S=\overline H$. Each point of $\overline H\setminus H$ has price $b$. If one lay in $E$, it would belong to $\partial O$, and its descent in $E$ would enter $H$ by incidence. Thus $S\subset O$. Each point of $\overline H\setminus H$ is approached by cheaper points, hence is regular by the local minimum assertion. Incidence now makes $S$ relatively open in $K$ there as well.

In both cases take an open neighborhood of $S$ whose closure misses the compact set $E\cup(K\setminus S)$. Its boundary is compact and disjoint from $K$. Every path defining $b$ must cross this boundary, whose minimum price is strictly greater than $b$. This contradicts the infimum and proves regularity throughout $O$. The remaining inputs with $D\ge v(x)$ lie on the wall, where regularity has already been proved.
\end{proof}

Proposition~\ref{box} determines which protected products can matter at a nonregular input. Such a product with $v(x)\le D$ has at most one controller. We next choose a finite set of representatives. Section~\ref{sec:proofcount} will show why the perturbation selects exactly the strict representatives at these inputs.

\section{The remaining safe products}\label{sec:labels}

A \emph{line} fixes the opponents at a pure background and lets player $i$ mix over the entire safe menu there, of size at least two. A line with $m$ safe actions is an $(m-1)$-simplex. We call $i$ the owner of the line $B$. Choose a target split $t_B$ on its menu. If the best off-menu receipt is below $\ell_i$, use the consequence of Lemma~\ref{floor} to give $i$ a live mean of at least $\ell_i$ at the background and a conditional mean receipt of at least $\ell_i$ after every opposing single change of positive hazard. Otherwise any split is allowed.

At a safe product call an action with positive conditional hazard an \emph{exterior} action. Outside $\many$, a safe product either is an isolated pure vertex with no controller or lies on exactly one line. In the latter case the controller owns the line and every alternative action of an opponent is exterior. This applies also at pure endpoints. Indeed two lines of different owners through a product would give two controllers, and two distinct lines of the same owner have different pure backgrounds.

Use the following finite list of \emph{labels}.
\begin{itemize}[nosep]
\item Isolated safe vertices with no controller.
\item A line target together with its background whenever this product lies outside $\many$. The target may be pure or mixed.
\end{itemize}
At a label every player $i$ with $v_i(x)<\ell_i$ enjoys the live and single-change bounds at level $\ell_i$. This follows from the target choice for the controller and from the consequence of Lemma~\ref{floor} for every other player, who has a unique safe reply. In particular all labels are protected.

\paragraph{A uniform decrease on the walls.}
At any label wall the singleton motion of Section~\ref{sec:live} from $D$ is feasible all the way to $t=h/32$. Indeed the tied owner's coordinate stays fixed. For any other $i$ with $D_i<z_i^*$, the label protects $i$ and the receipt is at least $z_i^*$. When $D_i\ge z_i^*$ the slack is at least $h/4$, whereas the motion changes a coordinate by at most $2t$. Lemma~\ref{motion} therefore gives a decrease of at least $\Delta=h^2/32$ while the label remains nonstrict.

\section{One perturbation of the one-stage game}\label{sec:fields}

\paragraph{What should the degree count?}
Let $V$ be a connected component of $\{D\in P:L(D)<a\}$. Think of a one-stage solution $y$ at $D\in V$ as sending $D$ to the output $G_y(D)$. A safe solution returns $D$ itself. An absorbing equilibrium sends it to a cheaper point by (2), possibly in a different component.

Why use Brouwer degree? The number of solutions may change with $D$. Their degree is a signed count that stays constant as long as the group being counted remains isolated. We will group solutions by the component containing their output.

Write $A(D)$ for the labels strict at $D$ and $I_V=\bigcap_{D\in V}A(D)$. We want the degree $k_V$ returning to $V$ to satisfy
\[
             k_V=|I_V| \qquad\text{(Proposition~\ref{prop:transport}).}
\]
At a minimum $v$ of $L$ in $V$, only safe solutions can contribute to $k_V$ in the limit. Our first task is to make each label in $A(v)$ contribute $+1$ and exclude all other safe solutions. This gives $k_V=|A(v)|$. Away from $v$ an absorbing solution can return to $V$, so constancy of degree alone does not imply persistence of the labels. Section~\ref{sec:transport} supplies the missing argument.

\paragraph{The equation.}
For continuous scores $S_{ia}(D,y)$, call $y$ a \emph{root} if every player uses only maximizers of its scores at $y$. Let $Q$ be Euclidean projection onto $X$. In the ambient row space use the equation
\begin{equation}
              u-Q\big(Qu+S(D,Qu)\big)=0 .                  \tag{5}\label{eq:projection}
\end{equation}
Every zero belongs to $X$, where the projection condition is exactly the maximization condition with scores held fixed. On a large open cube containing $X$ the Brouwer degree is one by deforming the subtracted map to a constant in $X$. We use additivity, excision and homotopy invariance of degree.

We vary a single real parameter $0<\delta<1/2$. The basic score is $H_i(a,y,D_i)$. We give every failed incentive test a weight equal to its shortfall. This makes the average score record the sum of squared shortfalls. A second term selects the chosen split on each line and has mean zero.

\paragraph{Tests.}
For player $i$ choosing $a$ against $y_{-i}$, the live test and the tests for single opposing changes have values
\[
 f_g(a)=\E_{a,y_{-i}}g_i-z_i^*,\qquad
 f_{jc}(a)=\E_{a,c,y_{-\{i,j\}}}[p(r_i-z_i^*)]
                  \quad(j\ne i,\ c\in A_j).
\]
Suppress $i,y$ in the list and extend each entry affinely to mixed actions. Index the tests by $r$ and define $e_i\ge0$ and the weighted score $J_i$ by
\[
 w_r=(-f_r(y_i))_+,\qquad e_i^2=\sum_r w_r^2,\qquad
 J_i(a)=\sum_r w_r f_r(a).
\]
Thus $\langle y_i,J_i\rangle=-e_i^2$ and $\sum_r w_r\le C e_i$, with $C$ depending only on the game. At a safe row $e_i=0$ means precisely that the row protects $i$.

Choose a continuous $\chi:X\to[0,1]$ equal to one near $\many$ and zero near all labels. This is possible since $\many$ is closed and the finitely many labels lie outside it. An empty set imposes no condition. Write $\theta=\delta\chi(y)$ and use the preliminary scores
\[
                  T_{ia}=H_i(a,y,D_i)+\theta J_i(a).
\]

\paragraph{Selecting a split.}
For a line $B$ owned by $i$, let $s_B$ be the sum of the owner's off-menu mass and the opponents' probabilities of leaving the pure background. If $s_B<\delta^2$, write $t$ for the owner's conditional split on the menu. To $T_i$ add on that menu
\[
 \lambda_B\big(t_B-t-\langle t,t_B-t\rangle\one\big),
 \qquad \lambda_B=(1-s_B/\delta^2)_+ .
\]
Use zero off the menu and outside this region. The correction is continuous for $\delta>0$. Two lines of the same owner have different pure backgrounds, so their departure sums add to at least one. At most one correction per player is active. The final scores $S$ are jointly continuous in $D,y,\delta$ for $\delta>0$.

At a root the correction averages to zero, so
\begin{equation}
 \max_a S_{ia}=\langle y_i,T_i\rangle
       =\E_y[p(r_i-D_i)]-\theta e_i^2 .                    \tag{6}\label{eq:average}
\end{equation}
On an active line the supported menu actions attain this same maximum. The correction has conditional mean zero too, so comparing the menu split to $t_B$ gives
\begin{equation}
 \max_a S_{ia}=\langle t,T_i\rangle
       \ge \langle t_B,T_i\rangle+\lambda_B\|t-t_B\|_2^2 .   \tag{7}\label{eq:target}
\end{equation}
Here menu distributions are extended by zero, and comparisons hold the scores fixed.

\paragraph{The limiting graph.}
Let $\Gamma$ consist of the limits of pairs $(D',y)$ of inputs and roots as $\delta\downarrow0$, with fiber $\Gamma_D$ at $D$. It is compact. If $(D,x)\in\Gamma$ and $q(x)>0$, no line correction can persist, since $s_B\to0$ would put $x$ on a safe line. The test terms vanish uniformly. Thus $x$ is an ordinary Nash row at $D$, and (2) gives strict descent. When $q(x)=0$ we need the following count.

\begin{proposition}\label{count}
At a nonregular $D$ the safe rows of $\Gamma_D$ are precisely the labels strict at $D$. Each is isolated in $\Gamma_D$ and has a fixed open isolator in which it is the only root of \eqref{eq:projection}, of degree $+1$, for all nearby inputs and all sufficiently small $\delta>0$.
\end{proposition}

\section{Proof of the local count}\label{sec:proofcount}

We prove Proposition~\ref{count} in two directions. First, a safe limit of roots must be a strict label. The difficulty is that the probability of absorption can vanish with the perturbation. We estimate its rate at binding floors, then use the estimate to identify the limit. Conversely, near each strict label we isolate a single root and compute its degree.

Take roots at $(D',y)$ with $\delta\downarrow0$, $(D',y)\to(D,x)$, $q(x)=0$ and $D$ nonregular. Write $q=q(y)$. All estimates are along this sequence. Constants may change from line to line.

By \eqref{eq:average} the maximal scores tend to zero. A menu action under an active correction has $P_{ia}(y)\le s_B<\delta^2$, since an opponent must leave the background for absorption. Thus each action with $P_{ia}(x)>0$ is eventually unadjusted apart from the vanishing test term. Its limiting score is nonpositive and equals zero if it is used infinitely often. Hence $v(x)\le D$, and every such action used infinitely often has $R_i^{ia}(x)=D_i$. This gives the owner condition in Lemma~\ref{limit}.

\subsection{One estimate at the binding floors}

Fix $i$ with $D_i=F_i$. We claim
\begin{equation}
      \E_y[p(r_i-D'_i)]\ \ge\ \tfrac12\theta e_i^2-C\delta^4 .   \tag{8}\label{eq:floor-test}
\end{equation}

\paragraph{No line correction for $i$.}
Freeze the weights at $y$. Independently for each opponent $j$, replace its draw by $c$ with probability $\theta w_{jc}$ for each $c$, keeping the original draw otherwise. This is feasible for small $\delta$. Put $W_0=\sum_{j,c}w_{jc}$. Apply (1) at $z_i^*$ to the perturbed product with $u=\theta w_g$. The terms for zero and one replacement give
\[
 \max_a\{(1-\theta W_0)H_i(a,y,z_i^*)+\theta J_i(a)\}
                 \ge -C\theta^2 e_i^2 .
\]
Indeed, the errors from expanding the zero and single replacement probabilities and the probability of multiple replacements are $O(\theta^2W_0^2)$. Perturbing the live term costs $O(\theta^2w_g W_0)$. Both bounds use $\sum_r w_r\le C e_i$.

Eventually $z_i^*-D'_i\ge h/8$. Thus for every action,
\[
 H_i(a,y,D'_i)-(1-\theta W_0)H_i(a,y,z_i^*)
       \ge (h/8-2\theta W_0)P_{ia}(y)\ge0 .
\]
Consequently \eqref{eq:average} bounds the left side of \eqref{eq:floor-test} below by $(\theta-C\theta^2)e_i^2$.

\paragraph{An active line for $i$.}
There are finitely many lines. Fix any one active along a subsequence. Its background is $x_{-i}$, so its off-menu maximum is $v_i(x)\le F_i<\ell_i$. Its target $t_B$ therefore satisfies both guarantees of Section~\ref{sec:tree}. The sum of the opponents' departure probabilities is at most $\delta^2$. At the target, zero departures give zero hazard and a single departure gives nonnegative expected score at $D'_i<\ell_i$ conditional on the departing action. By independence, summing over pairs bounds the probability of two or more departures by $s_B^2/2\le\delta^4/2$. Also each test at the target is nonnegative at the background and changes by $O(\delta^2)$ against the actual opponents. Hence
\[
 \langle t_B,T_i\rangle\ge -C\delta^4-C\theta e_i\delta^2
              \ge -C'\delta^4-\tfrac12\theta e_i^2 .
\]
Equations \eqref{eq:target} and \eqref{eq:average} now give \eqref{eq:floor-test}. The size of the positive coefficient in \eqref{eq:target} is immaterial here.

\paragraph{Consequences.}
If $q/\delta^4$ were unbounded, take a subsequence on which it tends to infinity. Dividing \eqref{eq:floor-test} by $q$ gives $\liminf R_i(y)\ge F_i$ at every binding floor. Lemma~\ref{limit} would make $D$ regular. This argument also works with no binding floors. Since $|\E_y[p(r_i-D'_i)]|\le2q$, we have proved
\begin{equation}
 q=O(\delta^4),\qquad
 e_i=O(\delta^{3/2})\quad\text{if }D_i=F_i\text{ and }\chi(y)=1.     \tag{9}\label{eq:rates}
\end{equation}
In the second assertion each test has shortfall at most $O(\delta^{3/2})$. Dividing by any hazard at least $c'\delta$ for a fixed $c'>0$ still gives a vanishing error.

\subsection{Identifying the safe limit}

\paragraph{Outside $\many$.}
An isolated safe vertex is already a label. Otherwise $x$ lies on a unique line $B$ of owner $i$. Every off-menu action of $i$ and every opposing departure has positive conditional hazard at $x$, hence at least a fixed $c>0$ near $x$. Summing the corresponding probabilities player by player gives $s_B\le nq/c=O(\delta^4)$. Thus $\lambda_B\to1$. All menu scores $T_{ia}$ tend to zero, so \eqref{eq:target} forces the limiting split to be $t_B$. The label is strict, since $v(x)\le D$ and every wall of a label is regular.

\paragraph{In $\many$.}
Now $\theta=\delta$ eventually. Suppose $x$ fails to protect some $i$ with $v_i(x)<z_i^*$. Then $e_i$ stays bounded away from zero by continuity. By \eqref{eq:rates} this player has $D_i>F_i$, and by \eqref{eq:average} its maximal score is at most $-c\delta$ for some $c>0$.

Choose a fixed distribution $t_i$ on the safe replies to $x_{-i}$ satisfying both guarantees of Section~\ref{sec:tree}. If a line correction for $i$ occurs infinitely often, pass to a subsequence with one fixed line active and take its target for $t_i$. The target qualifies because the background is $x_{-i}$ and $v_i(x)<\ell_i$. If no line acts infinitely often, discard the finitely many active terms. In either case
\[
 -c\delta\ \ge\ \max_a S_{ia}\ \ge\ \langle t_i,T_i\rangle
          \ \ge\ -2p'-o(\delta),\qquad p'=\E_{t_i,y_{-i}}p .
\]
The middle inequality follows from \eqref{eq:target} when a line is active and from ordinary maximization otherwise. For the last inequality, each test at $t_i$ is nonnegative in the limit and the weights are bounded. Thus $p'\ge c'\delta$ for some $c'>0$. This already rules out the active case, where $p'\le s_B<\delta^2$.

Each binding player $j$ differs from $i$. Write $f^{(j)}_{ia}$ for player $j$'s test when $i$ switches to $a$. Each test is at least $-e_j$, so
\[
 \E_{t_i,y_{-i}}[p(r_j-z_j^*)]=\sum_{a\in A_i}t_i(a) f^{(j)}_{ia}(y_j)\ge -e_j .
\]
By \eqref{eq:rates} and $p'\ge c'\delta$, the conditional receipt is therefore at least
$z_j^*-e_j/p'\ge z_j^*-O(\sqrt\delta)$.
Replace $y_i$ by $(1-\delta)y_i+\delta t_i$. The resulting rows still converge to $x$. Their hazard is $(1-\delta)q+\delta p'\ge c'\delta^2$ and the old share is at most $q/(\delta p')=O(\delta^2)$. Thus all binding floors are respected in the limit. Every action added by $t_i$ has zero conditional hazard at $x$. Any action of positive limiting hazard used infinitely often was therefore used infinitely often in the original rows, giving the owner equality. The modified rows need not be roots. Lemma~\ref{limit} uses only their hazards, receipts and these equalities, and again contradicts nonregularity. This proves protection, and Proposition~\ref{box} excludes $x\in\many$.

\subsection{Isolation and degree}\label{sec:isolation}

Fix a label $x^*$ strict at any input $D$. On a small fixed ball around it $\chi=0$, and for small $\delta$ only the line containing the label, if any, can act. Freeze the exterior actions at $x^*$. By strictness their unadjusted scores are uniformly negative near $(D,x^*)$. Each originally supported action has score tending to zero as the row tends to $x^*$, uniformly in small $\delta$ and nearby inputs. Indeed its hazard tends to zero and each possible line correction is bounded by $2\|t-t_B\|_\infty$. Thus each such action beats all exteriors of its player. The label itself is a root.

Interpolate the scores linearly to $x^*-y$ with an additional 2 subtracted on exteriors, using $y=Qu$ in \eqref{eq:projection}. The same strict comparisons hold throughout on a small fixed ball, so no zero uses an exterior. At an isolated vertex this leaves just the label. On a line it fixes the opponents at the background, leaving $s_B=0$ and menu scores $t_B-t$ up to a common scalar at both ends of the homotopy. Comparison with $t_B$ forces $t=t_B$ throughout, even for a pure target. Writing $E$ for the exterior coordinates, the endpoint projection is $Q(x^*-2\one_E)=x^*$ since $\langle-2\one_E,v-x^*\rangle=-2\sum_{(i,a)\in E}v_i(a)\le0$ for all $v\in X$. Thus the endpoint map is $u-x^*$ and its degree is $+1$. The same fixed ball also isolates $x^*$ in the limiting fiber, proving Proposition~\ref{count}. \hfill$\square$

\section{Transporting the count}\label{sec:transport}

The local count tells us which labels are strict at a minimum. We now ask whether one of them can lose strictness elsewhere in the same component. The proof uses sublevel and recurrence ideas from quitting games \cite{otte,mou,mou2}.

\subsection{Grouping roots by their outputs}

At input $y\in P$ assign to each ambient row $u$ the continuous output
\[
                      o(y,u)=\clip_P G_{Qu}(y),
\]
where $\clip_P$ projects coordinatewise onto $P$. On $\Gamma$ a safe root returns $y$ and a positive-hazard root has strictly cheaper output in $P$ by (2). Thus clipping has no effect there.

We compute all Brouwer degrees for \eqref{eq:projection} at sufficiently small \emph{positive} $\delta$. The limiting graph tells us how to group the roots. We need the price comparison only on $\Gamma$.

Suppose disjoint relatively open sets in $P$ cover $o(y,\Gamma_y)$. Only finitely many are occupied, by compactness. Their inverse images in $\Gamma_y$ are disjoint compact groups. Take bounded open isolators around them in the large cube of \eqref{eq:projection}, with disjoint closures whose outputs stay in their assigned sets at $y$.

The same isolators work throughout a relative ball about $y$ for all $0<\delta<\delta_0$ for some $\delta_0>0$. Outputs on the closures stay in their sets by continuity. If the isolators failed to contain all roots, we could take inputs tending to $y$ and parameters tending to zero with a root outside their union. A cluster point would lie in $\Gamma_y$ outside that open union. In particular no zero lies on their boundaries. Moving the input and the positive parameter together gives a homotopy on this product of a ball and an interval. Thus the degree in each group is a single locally constant integer. Unoccupied groups count zero. Excision identifies counts made with different isolators by taking a common sufficiently small parameter at the input of comparison.

At a nonregular $y$ we can first remove the isolators of the strict labels in Proposition~\ref{count}. These labels each contribute one and return the current input throughout a neighborhood. The remainder of the limiting fiber is compact, with all outputs strictly cheaper than $y$. We may group this remainder by the same argument.

For a component $V$ of $\{L<a\}$ and an input $y\in V$, every limiting output lies in $\{L<a\}$. Group the roots by \emph{all} the components of this set. The degree into $V$ is locally constant in $y$, hence constant on $V$ by connectedness. Denote it by $k_V$.

\subsection{The global count and the first loss of a label}

\begin{proposition}[The global count]\label{prop:transport}
Under the standing supposition, for every level $a$ and every component $V$ of $\{L<a\}$, the degree returning to $V$ equals the number of labels strict throughout $V$.
\begin{equation}
                 k_V=|I_V|,\qquad I_V=\bigcap_{y\in V} A(y).
                 \tag{10}\label{eq:transport}
\end{equation}
\end{proposition}

\noindent\emph{Proof.} The relative boundary of $V$ lies at level $a$, so $L$ attains its minimum over $\overline V$ at some $v\in V$. This point is nonregular since a local descent would stay in $V$. No cheaper output at $v$ lies in $V$. Proposition~\ref{count} therefore gives
\[
                  k_V=|A(v)|,\qquad I_V\subseteq A(v).
\]
Thus \eqref{eq:transport} is equivalent to $A(v)=I_V$. If a label strict at $v$ loses strictness, how high must the price rise along a path from $v$ to that loss? The infimum of these heights will let us compare $V$ with smaller components.

Cover $P$ by finitely many relatively open boxes on each of which $L$ oscillates by less than the wall decrease $\Delta$ of Section~\ref{sec:labels}. If the claim fails, choose among all counterexamples at all levels a component $V$ meeting the fewest boxes. At its minimum $v$ choose one lost label and set
\[
                 x_0\in A(v)\setminus I_V,\qquad E=P\setminus O_{x_0}.
\]
The closed set $E$ meets $V$. Let $b$ be the infimum of the maximum price along continuous paths in $V$ from $v$ to $E$. Such paths exist by path connectedness. Each has compact image in $V$ and meets the wall of $x_0$. The wall descent stays in $V$, so the wall price is at least $L(v)+\Delta$. Hence
\[
                       L(v)+\Delta\le b<a .
\]

Let $\mathcal D$ consist of the components $H$ of $\{L<b\}$ contained in $V$ that meet $E$. Put $B=\bigcup_{H\in\mathcal D}H$. The component containing $v$ misses $E$, since a path in it to $E$ would have maximum price less than $b$. It contains every cover box containing $v$, by connectedness and the oscillation bound. Each $H\in\mathcal D$ thus meets strictly fewer boxes than $V$. By minimality,
\[
                 k_H=|I_H|,\qquad x_0\notin I_H
                      \quad(H\in\mathcal D).
\]

\subsection{Separating the closed sublevel}

Below $b$ the component containing $v$ is separate from every $H\in\mathcal D$. At level $b$ their closures might meet. To rule this out we track the degree sent into each $H$ from the side containing $v$. It starts at zero. At a possible meeting point we will see why this zero forces $H$ to retain the very label $x_0$ it has lost.

Set $K=V\cap\{L\le b\}=\overline V\cap\{L\le b\}$, which is compact. Write
\[
               U=K\setminus(E\cup\overline B).
\]
At inputs in $U$, group outputs by the open sets $H\in\mathcal D$ and the single open set $P\setminus\overline B$. These sets cover the limiting outputs. Indeed the input itself is outside $\overline B$, and any cheaper point has price below $b$. Its open component there either belongs to $\mathcal D$ or is disjoint from $\overline B$. This includes components outside $V$.

Let $\Sigma$ consist of the points of $U$ where the degree into \emph{each} $H\in\mathcal D$ is zero. Tracking each component separately prevents cancellation of signed degrees. The condition is locally constant in $U$, even for infinitely many components, since only finitely many groups can be occupied locally. Thus $\Sigma$ is open in $K$ and closed in $U$. It contains $v$, since the open component of $v$ below $b$ misses $B$ and no cheaper output there enters $V$.

We show that $\Sigma$ is closed in $K$. Let $y$ lie in its closure there. Since $\Sigma\subset O_{x_0}$, we have $y\ge v(x_0)$. Thus if $y\in E$ it lies on the wall of $x_0$.

\paragraph{If $y$ is regular.}
By incidence in Section~\ref{sec:eliminate}, one component $C$ below $b$ has $y\in\overline C$ and contains all nearby points of price below $b$. All nearby points of $K$ lie in $\overline C$. For $L(y)<b$ this follows directly from openness. Since $y\in V$ and $b<a$, we have $C\subseteq V$. If $y\in\overline B$, then $C$ meets $B$ and hence belongs to $\mathcal D$. If $y\in E$, the wall descent enters $C$ while staying in $E$, so again $C\in\mathcal D$. Either case puts a neighborhood of $y$ in $K$ inside $\overline B$, contradicting $y\in\overline\Sigma$. Thus $y\in U$.

\paragraph{If $y$ is nonregular.}
There is no label wall at $y$, so $A$ is locally constant and $x_0\in A(y)$. Remove the strict label isolators and group the remaining roots by the same targets as above. This works even at $y\in\overline B$ because every remaining limiting output is strictly cheaper. On a relative neighborhood $W$ of $y$ in $K$, the labels stay fixed and the remaining degree $d_H$ into each $H\in\mathcal D$ is constant. At a point of $\Sigma\cap W$ the labels return that point outside $B$, so every $d_H=0$.

If $y\in\overline B$, choose just one $H\in\mathcal D$ meeting $W$ and fix $z\in H\cap W$. At this fixed $z$, take one positive $\delta$ small enough for both the residual grouping on $W$ and the full component grouping at $z$. The labels now return to $H$. Excision and additivity give
\begin{equation}
        |I_H|=k_H=|A(y)|+d_H=|A(y)|.                       \tag{11}\label{eq:merger}
\end{equation}
But $I_H\subseteq A(z)=A(y)$ and $x_0\in A(y)\setminus I_H$, contradicting \eqref{eq:merger}. Thus $y\in U$ here too.

This proves that $\Sigma$ is open and closed in $K$. It contains $v$ and misses $E$. Choose a relatively open neighborhood of $\Sigma$ in $P$ whose closure misses the closed set $(P\setminus V)\cup E\cup(K\setminus\Sigma)$. Its compact boundary lies in $V$ and misses $K$. Every path defining $b$ must cross this boundary, whose minimum price is strictly greater than $b$. This contradicts the infimum and proves \eqref{eq:transport}. \hfill$\square$

\newpage

\pdfbookmark[2]{From the global count to Theorem 1}{conclusion}
\subsection*{From the global count to Theorem~\ref{th}}

\begin{proof}[Proof of the safe product proposition]
Take $a>\max_P L$. There is only one component, $P$, so the entire degree of \eqref{eq:projection} returns to it. Under the supposition that \eqref{eq:goal} fails, Proposition~\ref{prop:transport} gives
\[
             1=k_P=|I_P|=\left|\bigcap_{D\in P}A(D)\right|.
\]
The label in this intersection is protected by Section~\ref{sec:labels} and strict at $F$ because $F\in P$. This contradicts the supposition and proves \eqref{eq:goal}.
\end{proof}

\begin{proof}[Completion of Theorem~\ref{th} and Corollary~\ref{cor:alternatives}]
If $\mu=0$, Section~\ref{sec:tree} gives $(w,w,0)\in\K$ and implements the approximating trees. Choose the survival probability $b<\eps$. Every compliant path that absorbs within the tree does so by its depth. This proves~(i).

If $\mu>0$ and some pure profile has positive hazard, take a limit of the products in \eqref{eq:goal} as $h\downarrow0$. Section~\ref{sec:live} gives a single safe $x$ with
\[
 v_i(x)\le\ell_i\le\E_x g_i\quad(\text{all }i),\qquad
 \E_{a,x_{-j}}[p(r_i-\ell_i)]\ge0
 \quad(i\ne j,\ a\in A_j).
\]
Lemma~\ref{play} implements $w=\E_x g$ by playing this $x$ until an alarm. The last inequality gives the additional protection in~(ii). If every profile is safe, a Nash equilibrium of the live game satisfies~(ii) directly, since the individual bound in Lemma~\ref{floor} reduces to the one-stage minmax against product distributions.
\end{proof}

\pdfbookmark[1]{The mutually exposed triple at five players}{example-five}

\section*{The mutually exposed triple at five players}

In Lemma~\ref{pair}, suppose the first three players are controllers with floors $-1/128$ binding at $D$. The last two players have slack. Each pair of controllers can cause absorption, paying each participant at most $6/64$ and the third controller $-24/64$. No lottery over these receipts meets all three floors, since their sum is at most $-12/64<-3/128$ in every outcome.

For example, suppose a joint change by players 1 and 2 pays the controllers $(6,5,-24)/64$. Any positive step from $D$ violates the third floor. From a nearby input $z$ the step
\[
                t=\frac{z_3-F_3}{z_3+24/64}
\]
reaches that floor exactly. The first two controllers stay at or above their floors, strictly above for $t>0$, and the last two players retain slack for $z$ close to $D$. When $z_3=F_3$ the step is zero. In either case the endpoint and $D$ agree in coordinate 3, so player 3 can make the draw in \eqref{eq:slice}. This comparison works for any number of safe alternatives.

\newpage
\pdfbookmark[1]{Related work and scope}{related}

\section*{Related work and scope}

The equilibrium concerns initial incentives. The punishments need not be equilibria in continuation games. The horizon threshold may depend on the table. When no profile is safe, (2) already contradicts a price minimum, since a one-stage Nash equilibrium exists there.

For quitting games with finitely many players, see Otte \cite[Theorem~1 and Corollaries~3 and~5]{otte} and Moustakas \cite[Theorem~1 and its uniform corollary]{mou}. Moustakas \cite[Corollary~7.4]{mou2} allows unsuccessful attempts to absorb when exactly one pure profile is safe. Solan and Vieille \cite[Theorem~2.8 and Remark~2.9]{nonrect} treat positive recursive absorbing games whose nonabsorbing components are all nonrectangular.

We use Solan's minimal absorbing neighbors \cite{solan}, the identification argument of Alon et al.\ \cite{blame} and jointly controlled lotteries \cite{coins}. The price and the component count draw on the quitting-game arguments in \cite{otte,mou,mou2}. Here the coordinate comparison in Section~\ref{sec:pair} and the exclusion in Proposition~\ref{box} let us avoid computing a local degree at a profile where several players have alternative safe actions.

\paragraph{Use of AI tools.}
I used OpenAI Codex to develop and draft mathematical arguments, search the literature, run computational checks, and prepare the manuscript. Separate Codex sessions examined the proof for errors.


\begin{thebibliography}{9}\small
\setlength{\itemsep}{2pt}\setlength{\parsep}{0pt}
\bibitem{blame} N. Alon, B. Gunby, X. He, E. Shmaya and E. Solan.
\href{https://doi.org/10.1214/24-AAP2077}{Identifying the deviator}. \emph{Annals of Applied Probability} 34 (2024), 4694--4708.
\bibitem{mou} D. Moustakas. \href{https://hexagonmath.org/2612.02177v1}{Approximate Nash equilibria in quitting games}. Hexagon 2612.02177v1, 2026.
\bibitem{mou2} D. Moustakas. \href{https://hexagonmath.org/2612.02549v1}{Topological recurrence and approximate equilibria in absorbing games}. Hexagon 2612.02549v1, 2026.
\bibitem{neyman} A. Neyman. \href{https://arxiv.org/abs/2612.15000v1}{Lim-average equilibrium in stochastic games}. arXiv:2612.15000v1, 2026.
\bibitem{otte} W. M. Otte. \href{https://hexagonmath.org/2612.02039v1}{Periodic approximate equilibria in $n$-player quitting games}. Hexagon 2612.02039v1, 2026.
\bibitem{solan} E. Solan. \href{https://doi.org/10.1287/moor.24.3.669}{Three-player absorbing games}. \emph{Mathematics of Operations Research} 24 (1999), 669--698.
\bibitem{coins} E. Solan, O. N. Solan and R. Solan. \href{https://doi.org/10.1016/j.geb.2018.11.008}{Jointly controlled lotteries with biased coins}. \emph{Games and Economic Behavior} 119 (2020), 383--391.
\bibitem{nonrect} E. Solan and N. Vieille. \href{https://arxiv.org/abs/2512.04306v1}{Undiscounted equilibrium in positive recursive absorbing games with non-rectangular absorption structure}. arXiv:2512.04306v1, 2025.
\end{thebibliography}
\end{document}